\documentclass[aps,prl,twocolumn,superscriptaddress,nofootinbib]{revtex4-2}
\usepackage{amsmath,amssymb}
\usepackage{tikz}
\usetikzlibrary{arrows.meta,calc}
\usepackage[colorlinks=true,linkcolor=blue!60!black,citecolor=blue!60!black,urlcolor=blue!60!black]{hyperref}

\newcommand{\Tr}{\mathrm{Tr}}
\newcommand{\tr}{\operatorname{tr}}

\begin{document}

\title{Nonlocal integrable equations from string worldsheet symmetries}

\author{Ilmar Gahramanov}
\affiliation{Department of Physics, Bo\u{g}azi\c{c}i University, 34342 Bebek, Istanbul, T\"urkiye}
\affiliation{Center for Mathematics and its Applications, Khazar University, Mehseti St.\ 41, AZ1096, Baku, Azerbaijan}
\author{Ali Pazarci}
\affiliation{Department of Physics, Bo\u{g}azi\c{c}i University, 34342 Bebek, Istanbul, T\"urkiye}
\affiliation{Feza G\"ursey Center for Physics and Mathematics, Bo\u{g}azi\c{c}i University, 34684 \c{C}engelk\"oy, Istanbul, T\"urkiye}

\begin{abstract}
The nonlinear Schr\"odinger equation has one local and three nonlocal
reductions. We show that all four come from one complexified string sigma
model on $\mathbb R_t\times S^3$. It has a $\mathbb Z_2^4$ symmetry
generated by worldsheet reflections, complex conjugation and transposition.
At large spin, four fixed sets give the four reductions of the AKNS
hierarchy, and the third string flow gives the Korteweg-de Vries and the
local and nonlocal modified Korteweg-de Vries equations. After the Pohlmeyer
reduction eight fixed sets give eight reductions of the complex sine-Gordon
equation, and several appear to be new.
\end{abstract}

\maketitle

The nonlinear Schr\"odinger (NLS) equation is the compatibility condition of
the Zakharov-Shabat linear problem~\cite{Zakharov:1972}. In the AKNS
form~\cite{Ablowitz:1974ry} one starts from two independent complex fields,
\begin{equation}
 iq_t+q_{xx}+2q^2r=0,\qquad -ir_t+r_{xx}+2r^2q=0,
 \label{eq:AKNS}
\end{equation}
and imposes a reduction compatible with the dynamics. The local reduction
$r=s\,q^*$, $s=\pm1$, gives the focusing and the defocusing NLS equations. In
2013 Ablowitz and Musslimani observed that the nonlocal reduction
$r(x,t)=s\,q^*(-x,t)$ is also compatible with~\eqref{eq:AKNS}, and it gives
the PT-symmetric nonlocal NLS equation~\cite{Ablowitz:2013,Ablowitz:2016}
\begin{equation}
 iq_t(x,t)+q_{xx}(x,t)+2s\,q^2(x,t)\,q^*(-x,t)=0 .
 \label{eq:nNLS}
\end{equation}
The equation is invariant under the combined action of parity, time
reversal and complex conjugation, and the self-induced potential
$V=2s\,q(x,t)q^*(-x,t)$ satisfies the PT-symmetry condition
$V^*(-x,t)=V(x,t)$ of non-Hermitian quantum mechanics~\cite{Bender:1998ke}. It
has a Lax pair and infinitely many conservation laws, it can be solved by the
inverse scattering transform~\cite{Ablowitz:2016,Ablowitz:2016nzbc}, and its
$N$-soliton solutions are known~\cite{Yang:2017}. The one-soliton solution
generically blows up periodically in time~\cite{Ablowitz:2013}. A Hamiltonian formalism
for this equation was developed in~\cite{Pazarci:2026uqh}. Later Ablowitz
and Musslimani found two more reductions without complex conjugation~\cite{Ablowitz:2017}.
Altogether there are four types,
\begin{equation}
 \begin{aligned}
 &r=s\,q^*(x,t),\qquad &&r=s\,q^*(-x,t),\\
 &r=s\,q(x,-t),\qquad &&r=s\,q(-x,-t),
 \end{aligned}
 \label{eq:four}
\end{equation}
called local, PT-symmetric, reverse-time and reverse space-time. Their
shifted versions~\cite{Ablowitz:2021kzd} and the analogous reductions of
other flows of the hierarchy, such as the modified Korteweg-de Vries (mKdV)
and the sine-Gordon equations~\cite{Ablowitz:2017,Chen:2018,Ablowitz:2017sg,Gurses:2018neg}, have
been studied extensively.\footnote{The local NLS and Korteweg-de Vries
equations were recently obtained from four-dimensional Chern-Simons
theory~\cite{Costello:2019tri} in~\cite{Bittleston:2026tom}. We will
elaborate on the connections to our work in the future.} Nonlocal reductions
of relativistic models were also constructed~\cite{Basu-Mallick:2023uex,Li:2024bpu}. Some nonlocal equations are
related to local ones by complex changes of the
coordinates~\cite{Yang:2018}, and gauge-equivalent spin systems were found
in~\cite{Ma:2015,Gadzhimuradov:2016}.

In this Letter we show that all four reductions~\eqref{eq:four} come from one
construction in string theory. Strings on $\mathbb R_t\times S^3$ with large angular
momentum are described by the Landau-Lifshitz (LL)
model~\cite{Kruczenski:2003gt,Kruczenski:2004kw}, which is gauge equivalent
to the NLS equation~\cite{Takhtajan:1977rv,Zakharov:1979jc}. We find that the
complexified string sigma model has a group $\mathbb Z_2^4$ of discrete
symmetries. Four of its elements have fixed sets which give, in the
large-spin limit, the four reductions~\eqref{eq:four} and their analogues for
the whole AKNS hierarchy. The same construction combined with the Pohlmeyer
reduction~\cite{Pohlmeyer:1975nb,Lund:1976ze} gives eight reductions of the
complex sine-Gordon (CSG) system. Some of them exchange the two light-cone
coordinates, and as far as we know they have not been considered before. The
third flow of the string hierarchy, a local symmetry of the sigma model,
gives in the same way the local and the reverse space-time nonlocal mKdV
equations, and the Korteweg-de Vries (KdV) equation by the Miura map.

The string solutions in the nonlocal sectors are complex. They are selected
by a nonlocal analogue of the reality condition, and for the antilinear sectors the action and the
charges are real on them. It seems that complex string solutions play a
special role, and one needs to study them further. Details and further
results are given in~\cite{Gahramanov:2026ext}.

\textit{Complexified sigma model.} We collect the coordinates of $S^3$ into
the matrix
\begin{equation}
 g=\begin{pmatrix}X_1&-\tilde X_2\\ X_2&\tilde X_1\end{pmatrix},\qquad
 \det g=X_1\tilde X_1+X_2\tilde X_2=1 .
 \label{eq:gX}
\end{equation}
For the physical string $\tilde X_i=X_i^*$, i.e.\ $g\in SU(2)$. In
conformal gauge with $X^0=\kappa\tau$ the equations of motion and the Virasoro
constraints read
\begin{equation}
 \partial_+J_-+\partial_-J_+=0,\qquad \tr J_\pm^2=-2\kappa^2,\qquad J_\pm=\partial_\pm g\,g^{-1},
 \label{eq:pcm}
\end{equation}
with $\partial_\pm=\partial_\tau\pm\partial_\sigma$. The equations of motion
are the compatibility conditions of the Lax equations~\cite{Zakharov:1973pp}
\begin{equation}
 \partial_\pm\Psi(z)=\frac{J_\pm}{1\pm z}\,\Psi(z),\qquad \Psi(0)=g .
 \label{eq:Lax}
\end{equation}
The equations~\eqref{eq:pcm} are holomorphic in $g$, so they make sense for
$g\in SL(2,\mathbb C)$, i.e.\ for independent $X_i$ and $\tilde X_i$. As for
the AKNS system, the physical string is selected by a reality condition,
$g=(g^\dagger)^{-1}$, which plays the role of $r=q^*$. The simplest solution is the BMN string
$g_0=e^{i\kappa\tau\sigma_3}$~\cite{Berenstein:2002jq}, and below we set $\kappa=1$.

\textit{Discrete symmetries.} The complexified model~\eqref{eq:pcm} is
invariant under four operations,
\begin{equation}
 \begin{aligned}
 &P:\,g\mapsto g(\tau,-\sigma),\qquad &&T:\,g\mapsto g(-\tau,\sigma),\\
 &K:\,g\mapsto\bar g,\qquad &&\Tr:\,g\mapsto g^T,
 \end{aligned}
 \label{eq:generators}
\end{equation}
where $\bar g$ is the complex conjugate matrix. The reflections $P$ and $T$
exchange $\partial_+$ and $\partial_-$, and the transposition exchanges the left
and the right currents. All four preserve the Virasoro constraints. Up to
constant conjugations $g\mapsto hgh^{-1}$ they generate the group
$\mathbb Z_2^4$. The Lax equations~\eqref{eq:Lax} are preserved if the
generators also act on the spectral parameter, $P$ and $T$ as $z\mapsto-z$,
$K$ as $z\mapsto z^*$ and $\Tr$ as $z\mapsto1/z$.

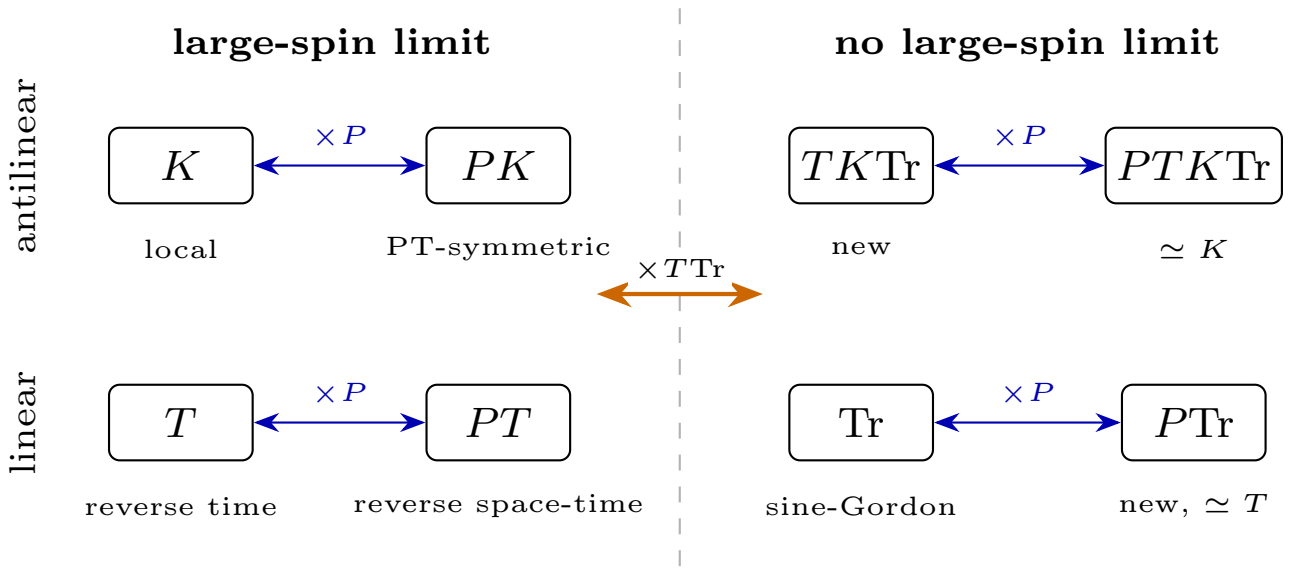
\begin{figure}[t]
\centering
\begin{tikzpicture}[>=Stealth,
  el/.style={draw,rounded corners=2pt,font=\footnotesize,minimum width=0.95cm,minimum height=0.5cm,inner sep=2pt,align=center,fill=white},
  lb/.style={font=\tiny,align=center}]
 \node[font=\scriptsize\bfseries] at (1.0,1.55) {large-spin limit};
 \node[font=\scriptsize\bfseries] at (5.6,1.55) {no large-spin limit};
 \draw[gray!60,dashed] (3.3,-1.9) -- (3.3,1.8);
 \node[font=\scriptsize,rotate=90] at (-1.05,0.75) {antilinear};
 \node[font=\scriptsize,rotate=90] at (-1.05,-0.95) {linear};
 \node[el] (K) at (0,0.75) {$K$};
 \node[el] (PK) at (2.1,0.75) {$PK$};
 \node[el] (T) at (0,-0.95) {$T$};
 \node[el] (PT) at (2.1,-0.95) {$PT$};
 \node[el] (KTr) at (4.5,0.75) {$TK\Tr$};
 \node[el] (PKTr) at (6.7,0.75) {$PTK\Tr$};
 \node[el] (Tr) at (4.5,-0.95) {$\Tr$};
 \node[el] (PTr) at (6.7,-0.95) {$P\Tr$};
 \node[lb] at (0,0.2) {local};
 \node[lb] at (2.1,0.2) {PT-symmetric};
 \node[lb] at (0,-1.5) {reverse time};
 \node[lb] at (2.1,-1.5) {reverse space-time};
 \node[lb] at (4.5,0.2) {new};
 \node[lb] at (6.7,0.2) {$\simeq K$};
 \node[lb] at (4.5,-1.5) {sine-Gordon};
 \node[lb] at (6.7,-1.5) {new, $\simeq T$};
 \foreach \a/\b in {K/PK,T/PT,KTr/PKTr,Tr/PTr}{
  \draw[<->,blue!70!black] (\a) -- node[above=0pt,font=\tiny] {$\times P$} (\b);}
 \draw[<->,thick,orange!80!black] (2.75,-0.1) -- node[above=1pt,font=\tiny,black,fill=white,inner sep=1pt] {$\times T\Tr$} (3.85,-0.1);
\end{tikzpicture}
\caption{The eight elements of the symmetry group which halve the number of
fields. The four elements on the left give the four
reductions~\eqref{eq:four} of the AKNS hierarchy. The four on the right give
reductions of the CSG system only. The sign $\simeq$ denotes equivalence under the
complex Lorentz transformation~\eqref{eq:boost}.}
\label{fig:group}
\end{figure}

To see which elements give reductions, we use the Pohlmeyer fields. One defines a complex angle $\alpha$ and a complex phase
$\chi$ by $\cos2\alpha=-\frac12\tr(J_+J_-)$ and
$\partial_\pm\chi=\tr\bigl(\partial_\pm J_\pm[J_\pm,J_\mp]\bigr)/(16\sin^2\alpha)$.
The fields $\psi=\sin\alpha\,e^{i\chi}$ and $\tilde\psi=\sin\alpha\,e^{-i\chi}$
satisfy~\cite{Pohlmeyer:1975nb,Lund:1976ze,Hollowood:2009tw}
\begin{equation}
 \partial_+\partial_-\psi+\frac{\tilde\psi\,\partial_+\psi\,\partial_-\psi}{1-\psi\tilde\psi}
 +\psi\,(1-\psi\tilde\psi)=0
 \label{eq:csg}
\end{equation}
and the same equation with $\psi$ and $\tilde\psi$ exchanged. For the physical
string $\tilde\psi=\psi^*$ and~\eqref{eq:csg} is the CSG equation, which is
the first negative flow of the AKNS hierarchy~\cite{Aratyn:2000wr}. Thus the
system~\eqref{eq:csg} plays for the CSG equation the role that the AKNS system
plays for the NLS equation. From the definitions one finds
\begin{equation}
 \begin{aligned}
 &P:\chi\mapsto\chi(\tau,-\sigma),\qquad &&T:\chi\mapsto-\chi(-\tau,\sigma),\\
 &K:\chi\mapsto\chi^*,\qquad &&\Tr:\chi\mapsto-\chi,
 \end{aligned}
\end{equation}
while $\sin^2\alpha$ is reflected or conjugated in the same way and is
invariant under $\Tr$. Hence $T$, $K$ and $\Tr$ exchange $\psi$ and
$\tilde\psi$, and $P$ does not. The fixed set of an element relates
$\tilde\psi$ to $\psi$, i.e.\ it halves the number of fields, if and only if the
element contains an odd number of the generators $T$, $K$ and $\Tr$. There are
eight such elements, shown in Figure~\ref{fig:group}.

\textit{Fixed sets.} Combined with constant conjugations, the four elements
without the transposition become involutions, and their fixed sets are given
by one formula,
\begin{equation}
 g(\tau,\sigma)=\epsilon\,\Sigma\bigl[g(\rho(\tau,\sigma))^\star\bigr]^{-1}\Sigma,
 \label{eq:unified}
\end{equation}
where $\Sigma\in\{\mathbf 1,\sigma_3\}$ and $\epsilon=\pm1$. Here $\rho$ is
one of the four reflections of the worldsheet: the identity,
$\sigma\mapsto-\sigma$, $\tau\mapsto-\tau$ and $(\tau,\sigma)\mapsto(-\tau,-\sigma)$. The operation
$\star$ is the Hermitian conjugation if $\rho$ preserves the direction of
$\tau$ and the transposition if $\rho$ reverses it. This rule is fixed by the
BMN string, which satisfies~\eqref{eq:unified} only for this choice. For the
trivial reflection and $\epsilon=+1$ one gets $SU(2)$ for $\Sigma=\mathbf 1$ and $SU(1,1)$ for
$\Sigma=\sigma_3$. The currents of the transformed field
are expressed through the currents at the reflected point, e.g.\
$J'_\pm(\sigma)=-\Sigma J_\mp(-\sigma)^\dagger\Sigma$ for $\sigma\mapsto-\sigma$.
Hence the fixed sets are preserved by the dynamics and by the Virasoro
constraints, and the spectral parameter is mapped as
\begin{equation}
 z\mapsto z^*,\qquad z\mapsto-z^*,\qquad z\mapsto-z,\qquad z\mapsto z,
 \label{eq:spectral4}
\end{equation}
respectively. For the two antilinear cases the action and the charges $E$,
$J_{L,R}$ are real on the fixed sets. In the coordinates~\eqref{eq:gX} the
PT-symmetric sector with $\Sigma=\mathbf 1$ reads
\begin{equation}
 \tilde X_i(\tau,\sigma)=\epsilon\,X_i^*(\tau,-\sigma),\qquad
 \sum_iX_iX_i^*(\tau,-\sigma)=\epsilon,
\end{equation}
which is the string counterpart of the defocusing reduction
$r(x)=-q^*(-x)$. The physical condition $\tilde X_i=X_i^*$ is replaced by a
condition which relates the two fields at mirror points. Real strings in the nonlocal fixed sets
are symmetric under the corresponding reflection, and for them the nonlocal
equations reduce to the local ones. Hence nonlocal dynamics requires complex
string solutions.

\textit{Large-spin limit.} At large angular momentum the spin field
$S=g\sigma_3g^{-1}$ obeys, at leading order, the LL equation
$S_t=\frac i2[S,S_{xx}]$ with $\sigma=cR\,x$ and $\tau=2c^2R^2\,t$, where $R\to\infty$ and $c>0$ is
arbitrary~\cite{Kruczenski:2003gt}. The
gauge transformation $S=\Psi_0^{-1}\sigma_3\Psi_0$, where $\Psi_0$ solves the
AKNS linear problem at zero spectral parameter, maps the LL equation to the AKNS
system~\cite{Takhtajan:1977rv,Zakharov:1979jc}. The conditions~\eqref{eq:unified}
give $S(\tau,\sigma)=\Sigma\,S(\rho(\tau,\sigma))^{\star}\Sigma$, and the gauge transformation
maps them to the four reductions~\eqref{eq:four} with $s$ fixed by $\Sigma$. For instance, for $\sigma\mapsto-\sigma$ the twist
$\Sigma=\sigma_3$ gives the focusing equation~\eqref{eq:nNLS} and
$\Sigma=\mathbf 1$ the defocusing one. This is opposite to the local case, where
$\Sigma=\mathbf 1$ gives the focusing equation, because $\partial_x$ changes
sign under the reflection. For the two linear reductions the sign
$s$ is a matter of convention, since it is changed by $q\mapsto iq$,
$r\mapsto-ir$.

\begin{figure}[t]
\centering
\begin{tikzpicture}[>=Stealth,scale=0.63,every node/.style={font=\scriptsize}]
 \newcommand{\cross}[2]{\draw[thick,#2] ($#1+(-0.11,-0.11)$) -- ($#1+(0.11,0.11)$); \draw[thick,#2] ($#1+(-0.11,0.11)$) -- ($#1+(0.11,-0.11)$);}
 \newcommand{\zero}[2]{\draw[thick,#2] #1 circle (0.11);}
 \begin{scope}
  \draw[->,gray] (-2.3,0) -- (2.4,0) node[right,black] {$\mathrm{Re}\,z$};
  \draw[->,gray] (0,-1.9) -- (0,2.0) node[above,black] {$\mathrm{Im}\,z$};
  \cross{(1,0)}{black} \cross{(-1,0)}{black}
  \node[below] at (1,-0.12) {$1$}; \node[below] at (-1,-0.12) {$-1$};
  \cross{(0,1.5)}{red!70!black} \node[right] at (0.15,1.5) {pole $ia$};
  \zero{(0,-1.2)}{blue!70!black} \node[right] at (0.15,-1.2) {zero $-ib$};
  \node at (0,-2.45) {string, $a=Ra_0$, $b=Rb_0$};
 \end{scope}
 \draw[->,very thick,gray] (2.85,0.35) -- (4.15,0.35) node[midway,above,black] {$k=-\frac{cR}{z}$};
 \begin{scope}[xshift=7.0cm]
  \draw[->,gray] (-2.5,0) -- (2.6,0) node[right,black] {$\mathrm{Re}\,k$};
  \draw[->,gray] (0,-1.9) -- (0,2.0) node[above,black] {$\mathrm{Im}\,k$};
  \cross{(2.0,0)}{black} \cross{(-2.0,0)}{black}
  \node[below] at (2.0,-0.12) {$cR$}; \node[below] at (-2.0,-0.12) {$-cR$};
  \draw[->,gray] (2.15,0.3) -- (2.5,0.3); \draw[->,gray] (-2.15,0.3) -- (-2.5,0.3);
  \zero{(0,1.1)}{red!70!black} \node[right] at (0.15,1.1) {$i\eta_1$};
  \cross{(0,-0.8)}{blue!70!black} \node[right] at (0.15,-0.8) {$-i\eta_2$};
  \node at (0,-2.45) {NLS, $\eta_1=c/a_0$, $\eta_2=c/b_0$};
 \end{scope}
\end{tikzpicture}
\caption{The map between the string and the NLS spectral parameters. The pole
and the zero of the nonlocal giant magnon go to the eigenvalues of the
Ablowitz-Musslimani soliton. The Lax poles $z=\mp1$ go to $k=\pm cR$ and move to
infinity as $R\to\infty$.}
\label{fig:spectral}
\end{figure}
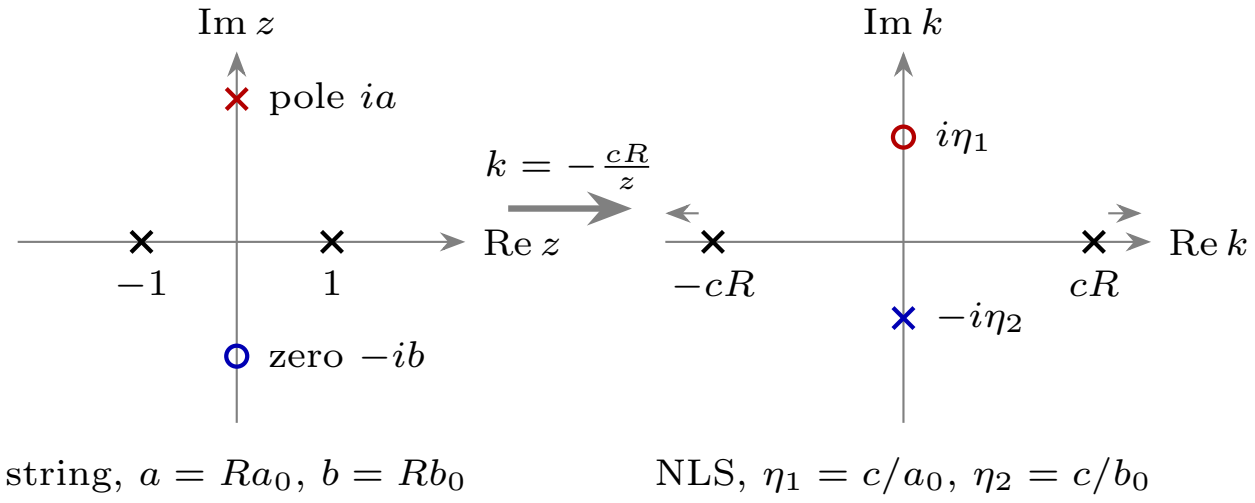

The same result can be seen directly from the spectral parameter. Under
$k=-cR/z$ the string vacuum phase $Z(z)=(\tau-z\sigma)/(1-z^2)$ becomes
\begin{equation}
 Z=-\frac{kx+2k^2t}{1-k^2/(cR)^2}=-\sum_{n\geq1}k^nt_n,
 \label{eq:phase}
\end{equation}
with $t_{2m+1}=x/(cR)^{2m}$ and $t_{2m+2}=2t/(cR)^{2m}$, see
Figure~\ref{fig:spectral}. This is the phase of the vacuum solution
$\exp(-i\sum_nk^nt_n\sigma_3)$ of the AKNS hierarchy with all higher times
switched on. Thus $\sigma$ carries all odd times $t_{\rm o}$ and $\tau$ carries
all even times $t_{\rm e}$. The spectral maps~\eqref{eq:spectral4} become
$k\mapsto k^*$, $-k^*$, $-k$, $k$, and the vacuum is invariant if the times are
reflected together with $\sigma$ and $\tau$. Hence the fixed
sets~\eqref{eq:unified} give
\begin{equation}
\begin{split}
 &r=s\,q^*(t_{\rm o},t_{\rm e}),\qquad r=s\,q^*(-t_{\rm o},t_{\rm e}),\\
 &r=s\,q(t_{\rm o},-t_{\rm e}),\qquad r=s\,q(-t_{\rm o},-t_{\rm e}),
\end{split}
\label{eq:hierarchy}
\end{equation}
for the whole hierarchy. For the NLS flow these are the four
reductions~\eqref{eq:four}. For the mKdV flow, with $x=t_1$ and $t\propto t_3$, one
obtains its four known reductions $r=s\,q^*$, $s\,q^*(-x,-t)$, $s\,q$ and
$s\,q(-x,-t)$~\cite{Ablowitz:2017}. Note that the reverse-time sector of the
NLS flow gives the local real reduction $r=s\,q$ of the mKdV flow.
Translating $\tau$ and $\sigma$ by constants, one obtains the space-time
shifted reductions~\cite{Ablowitz:2021kzd}, with a real shift in
the PT-symmetric case and complex shifts in the two linear cases. Thus the local and the three
nonlocal reductions correspond to the four reflections of the worldsheet.

Besides the positive flows, the phase~\eqref{eq:phase} contains flows with
poles at the images $k=\pm cR$ of the Lax poles. Such flows are related to the
negative flows of the AKNS hierarchy, which include the CSG
equation~\cite{Aratyn:2000wr}. The
transposition acts as $k\mapsto(cR)^2/k$ and exchanges the positive and the
negative flows. Therefore the four elements with $\Tr$
have no large-spin limit, and there are no further reductions of the NLS
equation from this construction.

\textit{Example.} Explicit solutions are obtained by the dressing
method~\cite{Zakharov:1973pp}. For a single pole $\mu$ and
zero $\nu$ of the dressing factor, either $\nu$ is the image of $\mu$ under the
spectral map, or $\mu$ and $\nu$ are separately fixed by it. In the
PT-symmetric sector with $\Sigma=\sigma_3$ and $\epsilon=-1$ we take
$\mu=ia$, $\nu=-ib$, $a,b>0$, on the imaginary axis, and the polarizations
$e=f=(1,1)^T$. The resulting string, which we call the nonlocal
giant magnon, has $X_2\propto e^{i\tau-i\phi}/\cos\theta$ with
\begin{equation}
 \theta=\Bigl(\frac1{1+b^2}-\frac1{1+a^2}\Bigr)\tau
 +i\Bigl(\frac a{1+a^2}+\frac b{1+b^2}\Bigr)\sigma
\end{equation}
and a phase $\phi$ of the same type. For $a=b=1$ it is the Hofman-Maldacena
magnon with $p=\pi$~\cite{Hofman:2006xt,Spradlin:2006wk}. For $a\neq b$ the
momentum is complex, $e^{ip}=-a/b$, while
$E-J_L=\frac{\sqrt\lambda}{2\pi}(a+b)$ and
$E-J_R=\frac{\sqrt\lambda}{2\pi}\bigl(\frac1a+\frac1b\bigr)$ are real and satisfy the dyonic magnon dispersion relation~\cite{Chen:2006gea}
continued to complex $p$. The solution is singular at $\sigma=0$ at the times
where $\cos\theta=0$. In Euclidean time $\tau=-i\tau_E$ one has
$\cos\theta\to\cosh u$ with real $u$, and the magnon becomes a regular real
solution with values in $SL(2,\mathbb R)$, up to a global symmetry. Its action
per unit Euclidean time, $\sqrt\lambda(a+b)/\bigl(\pi(1+ab)\bigr)$, is positive. With $a=Ra_0$, $b=Rb_0$ and $\eta_1=c/a_0$, $\eta_2=c/b_0$ one finds
the exact identity, valid for every $R$,
\begin{equation}
 S_{\rm string}(\tau,\sigma)=\sigma_3\,S_{\rm AM}\bigl(x,t;\{t_n\}\bigr)\,\sigma_3,
\end{equation}
where $S_{\rm AM}$ is the gauge image of the Ablowitz-Musslimani one-soliton
with eigenvalues $i\eta_1$, $-i\eta_2$~\cite{Ablowitz:2013}, evaluated at the
higher times of~\eqref{eq:phase}. As $R\to\infty$ the higher times vanish,
and the magnon becomes the nonlocal NLS soliton. Its periodic blow-up at $x=0$
is the image of the singularity of the magnon at $\sigma=0$.

\textit{Third flow and mKdV equations.} By~\eqref{eq:phase} the coordinate
$\sigma$ generates all odd flows in one fixed combination, so the mKdV time
$t_3$ cannot be varied independently of $x$. The missing time comes from the
higher flows of the sigma model, with the times $\tau_n^\pm$ defined by the
vacuum phase
\begin{equation}
 Z(z)=\sum_{n\geq1}\Bigl[\frac{\tau_n^+}{(1+z)^n}+\frac{\tau_n^-}{(1-z)^n}\Bigr],\qquad
 \tau_1^\pm=\frac{\tau\pm\sigma}2 .
 \label{eq:Zhier}
\end{equation}
The third flows are local,
\begin{equation}
 \begin{aligned}
 &\partial_{\tau_3^\pm}g\,g^{-1}=F(J_\pm,\partial_\pm),\\
 &F(J,\partial)=J-\frac12J\,\partial J-\frac14\partial^2J+\frac38(\partial J)^2J .
 \end{aligned}
 \label{eq:thirdflow}
\end{equation}
They are symmetries of~\eqref{eq:pcm}, including the Virasoro constraints,
for general solutions. They are of the type generated by the higher local
charges of the principal chiral model~\cite{Evans:1999mj}, with the
conservation law
$\partial_-\tr(\partial_+J_+)^2=2\,\partial_+\tr(J_+J_-)$.

The parity-odd combination
$\partial_y=\frac12(\partial_{\tau_3^-}-\partial_{\tau_3^+})$ adds the term
$y\,z(3+z^2)/(1-z^2)^3$ to the phase. For the dressed solutions with $\tau=0$,
$\sigma=cR\,x$ and $y=-4(cR)^3t$ one finds $Z=-(kx+4k^3t)+O(R^{-2})$ at fixed
$k$. Hence at large $R$ the field $S$ obeys the third flow of the LL
hierarchy,
\begin{equation}
 S_t+S_{xxx}+\frac32\bigl(S_x^2\,S\bigr)_x=0 ,
 \label{eq:LL3}
\end{equation}
which is gauge equivalent to the complex mKdV system
\begin{equation}
 q_t+q_{xxx}+6qr\,q_x=0,\qquad r_t+r_{xxx}+6qr\,r_x=0 .
 \label{eq:cmkdv}
\end{equation}
The group acts on $y$ as on $\sigma$. Therefore the fixed
sets~\eqref{eq:unified} give the four reductions of~\eqref{eq:cmkdv} listed
above, i.e.\ the complex mKdV~\cite{Hirota:1973} and the
mKdV~\cite{Wadati:1973} equations for $K$ and $T$, and their reverse
space-time nonlocal versions~\cite{Ablowitz:2017,Ma:2017cqk,Ji:2017} for $PK$
and $PT$, with both signs of $s$. For example, $PT$ gives
\begin{equation}
 q_t(x,t)+q_{xxx}(x,t)+6s\,q(x,t)\,q(-x,-t)\,q_x(x,t)=0 .
 \label{eq:nmkdv}
\end{equation}
Since $\sigma$ and $y$ are always reflected together, there are no
reverse-space or reverse-time reductions. The KdV equation is also obtained. On the fixed set of $T$ with $s=+1$ the Miura map
$w=q^2+iq_x$~\cite{Miura:1968} gives $w_t+6ww_x+w_{xxx}=0$. The nonlocal KdV
equations of~\cite{Gurses:2020kve} do not arise from the string on
$\mathbb R_t\times S^3$, and in~\cite{Gahramanov:2026kdv} we obtain them from
the complexified $SL(4,\mathbb C)$ sigma model.

In light-cone variables the relation to the mKdV flow is exact. In the frame
$G$ with $G^{-1}J_+G=i\sigma_3$ and off-diagonal $Q=-G^{-1}\partial_+G$, the
Lax equation for $\partial_+$ is the AKNS linear problem with the potential
$Q$ and $k=-1/(1+z)$, and
the flow $\tau_3^+$ is the complex mKdV flow~\eqref{eq:cmkdv} with
$x=\tau_1^+$ and $t=\tau_3^+/4$, for general solutions and without any limit.
The time $\tau_1^-$ generates a shifted negative flow, which is equivalent to
the system~\eqref{eq:csg}.

The nonlocal giant magnon evolved along $y$ at $\tau=0$ is regular. At large
$R$ it gives
\begin{equation}
 q=-(\eta_1+\eta_2)\,\frac{e^{(\eta_1-\eta_2)x-4(\eta_1^3-\eta_2^3)t}}
 {\cosh\bigl((\eta_1+\eta_2)x-4(\eta_1^3+\eta_2^3)t\bigr)} ,
 \label{eq:mkdvsol}
\end{equation}
which solves both nonlocal mKdV equations with $s=+1$. Unlike the
Ablowitz-Musslimani soliton, it has no finite-time singularities, and its
amplitude changes exponentially in time unless $\eta_1=\eta_2$.

\begin{table*}[t]
\caption{The eight elements of Figure~\ref{fig:group}, the fixed sets of the
complexified string sigma model, the maps of the spectral parameter $z$ and
the resulting reductions of the CSG system~\eqref{eq:csg} and of the AKNS
hierarchy. Here $\Sigma\in\{\mathbf 1,\sigma_3\}$ and $\epsilon,\varsigma,s=\pm1$.}
\label{tab:eight}
\begin{ruledtabular}
\begin{tabular}{lllll}
element & fixed set & spectral map & CSG reduction & AKNS reduction\\
\hline
$K$ & $g=\epsilon\,\Sigma[g(\tau,\sigma)^\dagger]^{-1}\Sigma$ & $z\mapsto z^*$ & $\tilde\psi=\varsigma\,\psi^*(\tau,\sigma)$, CSG equation & $r=s\,q^*(t_{\rm o},t_{\rm e})$\\
$PK$ & $g=\epsilon\,\Sigma[g(\tau,-\sigma)^\dagger]^{-1}\Sigma$ & $z\mapsto-z^*$ & $\tilde\psi=\varsigma\,\psi^*(\tau,-\sigma)$, new & $r=s\,q^*(-t_{\rm o},t_{\rm e})$\\
$T$ & $g=\epsilon\,\Sigma[g(-\tau,\sigma)^T]^{-1}\Sigma$ & $z\mapsto-z$ & $\tilde\psi=\psi(-\tau,\sigma)$, new & $r=s\,q(t_{\rm o},-t_{\rm e})$\\
$PT$ & $g=\epsilon\,\Sigma[g(-\tau,-\sigma)^T]^{-1}\Sigma$ & $z\mapsto z$ & $\tilde\psi=\psi(-\tau,-\sigma)$, reverse space-time & $r=s\,q(-t_{\rm o},-t_{\rm e})$\\
$\Tr$ & $g=\epsilon\,\Sigma\,g(\tau,\sigma)^T\Sigma$ & $z\mapsto1/z$ & $\tilde\psi=\psi(\tau,\sigma)$, sine-Gordon equation & none\\
$P\Tr$ & $g=\epsilon\,\Sigma\,g(\tau,-\sigma)^T\Sigma$ & $z\mapsto-1/z$ & $\tilde\psi=\psi(\tau,-\sigma)$, new, $\simeq T$ & none\\
$TK\Tr$ & $g=\epsilon\,\Sigma\,g(-\tau,\sigma)^\dagger\Sigma$ & $z\mapsto-1/z^*$ & $\tilde\psi=\varsigma\,\psi^*(-\tau,\sigma)$, new & none\\
$PTK\Tr$ & $g=\epsilon\,\Sigma\,g(-\tau,-\sigma)^\dagger\Sigma$ & $z\mapsto1/z^*$ & $\tilde\psi=\varsigma\,\psi^*(-\tau,-\sigma)$, $\simeq K$ & none\\
\end{tabular}
\end{ruledtabular}
\end{table*}

\textit{Complex sine-Gordon system.} The system~\eqref{eq:csg} is invariant
under the reflections of $\sigma$ and of $\tau$, under complex conjugation and
under the exchange $\psi\leftrightarrow\tilde\psi$. Hence it admits eight
reductions,
\begin{equation}
 \tilde\psi(\tau,\sigma)=\psi(\rho(\tau,\sigma)),\quad \tilde\psi(\tau,\sigma)=\varsigma\,\psi^*(\rho(\tau,\sigma)),
 \label{eq:csgeight}
\end{equation}
with $\varsigma=\pm1$, one linear and one antilinear for each reflection
$\rho$. In the linear case
a sign can be absorbed into a constant shift of $\chi$. By the counting above
all eight come from the string sigma model. The four elements without $\Tr$
give the fixed sets~\eqref{eq:unified}. The four elements with $\Tr$ give
\begin{equation}
 g(\tau,\sigma)=\epsilon\,\Sigma\,g(\rho(\tau,\sigma))^\star\,\Sigma,
 \label{eq:unifiedT}
\end{equation}
where now $\star$ is the transposition if $\rho$ preserves the direction of
$\tau$ and the Hermitian conjugation if $\rho$ reverses it. These sets also
contain the BMN string. For the trivial reflection
$\tilde\psi=\psi$ is the classic reduction to the sine-Gordon
equation for strings on $\mathbb R_t\times S^2$~\cite{Pohlmeyer:1975nb}. The results are collected in
Table~\ref{tab:eight}. In the sectors with a nontrivial spectral map there
are one-soliton solutions with $\nu$ equal to the image of $\mu$, with
polarizations $f=\Sigma e$ in the linear cases and $f=\Sigma e^*$ in the
antilinear cases. In the $PT$ sector the spectral map is trivial, and $\mu$
and $\nu$ are independent.

Dressing the BMN string with $N$ poles $\mu_a$ and zeros $\nu_a$ gives the
$N$-soliton solutions of~\eqref{eq:csg}~\cite{Date:1979,Barashenkov:1987},
and a reduction holds if each zero is the spectral image of a pole and the
polarizations are related as above. For example, the $P\Tr$ sector has no
localized moving one-soliton, but the string with
\begin{equation}
 \mu_1=e^{i\beta_1},\quad \mu_2=e^{-i\beta_2},\quad \nu_a=-\frac1{\mu_a},\quad 0<\beta_a<\pi,
 \label{eq:pairdata}
\end{equation}
and $e_1=(i,1)^T$, $e_2=(1,1)^T$, $f_a=\sigma_3e_a$ is regular and localized
in $\sigma$ at all times. It consists of two humps moving in opposite
directions, with the real charges
\begin{equation}
 E-J_L=E-J_R=\frac{\sqrt\lambda}{\pi}\bigl(\sin\beta_1+\sin\beta_2\bigr) .
 \label{eq:paircharges}
\end{equation}
For $\beta_1=\beta_2=\beta$ the amplitudes are constant, the velocities are
$\pm\cos\beta$, and~\eqref{eq:paircharges} is the energy of two giant magnons
with momenta $\pm2\beta$~\cite{Hofman:2006xt}.

The meaning of the reductions is clearer in the light-cone coordinates
$x^\pm=\tau\pm\sigma$. The reflection $\sigma\mapsto-\sigma$ exchanges $x^+$ and
$x^-$, while $\tau\mapsto-\tau$ exchanges them and changes their signs. Hence the
reductions marked as new in Table~\ref{tab:eight} read, up to the
equivalence~\eqref{eq:boost} between $T$ and $P\Tr$ discussed below,
\begin{equation}
\begin{split}
 PK:&\quad \tilde\psi(x^+,x^-)=\varsigma\,\psi^*(x^-,x^+),\\
 TK\Tr:&\quad \tilde\psi(x^+,x^-)=\varsigma\,\psi^*(-x^-,-x^+),\\
 P\Tr:&\quad \tilde\psi(x^+,x^-)=\psi(x^-,x^+).
\end{split}
\label{eq:new}
\end{equation}
For example, the $PK$ reduction gives the nonlocal CSG equation
\begin{equation}
 \partial_+\partial_-\psi
 +\frac{\varsigma\,\hat\psi^*\,\partial_+\psi\,\partial_-\psi}{1-\varsigma\,\psi\,\hat\psi^*}
 +\psi\,\bigl(1-\varsigma\,\psi\,\hat\psi^*\bigr)=0,
 \label{eq:ncsg}
\end{equation}
where $\hat\psi^*(x^+,x^-)=\psi^*(x^-,x^+)$, and the
other two are obtained by replacing $\hat\psi^*$ with $\psi^*(-x^-,-x^+)$ and
$\psi(x^-,x^+)$, respectively. The Pohlmeyer image of the nonlocal giant
magnon, $\psi=N e^{i(\phi-\tau)}/\cos\theta$ with
$N^2=(a+b)^2/\bigl((1+a^2)(1+b^2)\bigr)$, solves~\eqref{eq:ncsg} with
$\varsigma=+1$.

Some of the eight reductions are related by a symmetry of the
system~\eqref{eq:csg}, the complex Lorentz transformation
\begin{equation}
 (\tau,\sigma)\mapsto(i\sigma,i\tau),\qquad x^\pm\mapsto\pm i\,x^\pm,
 \label{eq:boost}
\end{equation}
which is the double Wick rotation used for the mirror theory of
magnons~\cite{Arutyunov:2007tc}.\footnote{On the string side this
transformation changes the sign of the Virasoro constraints, $\kappa\mapsto
i\kappa$. It is a symmetry of the Pohlmeyer-reduced system, not of the
sectors~\eqref{eq:unified} and~\eqref{eq:unifiedT} themselves.} A short
calculation shows that it maps the reduction of $PTK\Tr$ to the local one of
$K$, and the reduction of $P\Tr$ to the one of $T$, while the other four
reductions are mapped to themselves. Thus the eight reductions fall into six
classes, $\{K,PTK\Tr\}$, $\{PK\}$, $\{TK\Tr\}$, $\{\Tr\}$, $\{PT\}$ and
$\{T,P\Tr\}$.

The reverse space-time reductions, with both light-cone coordinates
reflected, are known for equations of sine-Gordon
type~\cite{Ablowitz:2017,Ablowitz:2017sg,Chen:2018}, including the AKNS$(-1)$
form of the CSG equation~\cite{Xu:2022cauchy}. Nonlocalities with an exchange
of the coordinates were introduced for Klein-Gordon systems
in~\cite{Jia:2022rvx}. As far as we know, the reductions~\eqref{eq:new} of
the CSG system have not been considered before.

\textit{Mixed flux.} Consider strings on
$\mathrm{AdS}_3\times S^3\times T^4$ with mixed flux~\cite{Cagnazzo:2012se,Hoare:2013lja}.
The Wess-Zumino term with coefficient $\mathsf q$ is odd under the reflections
of the worldsheet and under the transposition. For real $\mathsf q\neq0$ only
the elements with an even number of $P$, $T$ and $\Tr$ remain symmetries,
namely $K$, $PT$, $P\Tr$ and $TK\Tr$. Hence among the nonlocal NLS sectors only
the reverse space-time one survives exactly, together with two of the new CSG
reductions~\eqref{eq:new}. At leading order the large-spin limit gives the
LL equation in the moving coordinate $\sigma+\mathsf q\tau$, with the coupling rescaled by $1-\mathsf q^2$.
It is invariant under the reflection about the point $\sigma=-\mathsf q\tau$,
so the reduction to~\eqref{eq:nNLS} survives approximately, up to corrections
of relative order $1/R$.

\textit{Concluding remarks.} We have shown that the local and the three
nonlocal reductions of the AKNS hierarchy arise, in the large-spin limit, from
fixed sets of the discrete symmetries of one complexified string sigma model,
that the same symmetries give eight reductions of the CSG system, and that
the third flow of the string gives the local and the nonlocal mKdV equations
and the KdV equation. It would be interesting to develop the inverse scattering transform for the new CSG
equations~\eqref{eq:new}, in particular for the $TK\Tr$ sector, whose
spectral map $z\mapsto-1/z^*$ has no fixed points. It would also be
interesting to understand the role of the complex string solutions in these
sectors as saddle points of the string path integral, and to study their
quantization. On the fixed sets the spectral curve inherits the involutions
of Table~\ref{tab:eight}, e.g.\ $z\mapsto-z^*$ in the PT-symmetric sector, so
the finite-gap description of these sectors is another natural question. For
strings on $\mathbb R_t\times S^5$ the same fixed sets give the local and the
nonlocal reductions of the vector NLS equation~\cite{Gahramanov:2026s5}.

\begin{acknowledgments}
The authors thank Nadir Ghazanfari for fruitful discussions on nonlocal
integrable equations. The authors are supported by the Istanbul Integrability and Stringy
Topics Initiative (istringy.org). I.G. is also supported by
Bo\u{g}azi\c{c}i University Research Fund under grant number Y26. The
drafting of this paper and the computational checks were carried out with the assistance of Claude
(Anthropic) and ChatGPT (OpenAI).
\end{acknowledgments}

\bibliography{refs}

@article{Ablowitz:1974ry,
    author = "Ablowitz, Mark J. and Kaup, David J. and Newell, Alan C. and Segur, Harry",
    title = "{The inverse scattering transform-Fourier analysis for nonlinear problems}",
    doi = "10.1002/sapm1974534249",
    journal = "Stud. Appl. Math.",
    volume = "53",
    pages = "249--315",
    year = "1974"
}

@article{Bender:1998ke,
    author = "Bender, Carl M. and Boettcher, Stefan",
    title = "{Real spectra in non-Hermitian Hamiltonians having $\mathcal{PT}$ symmetry}",
    eprint = "physics/9712001",
    archivePrefix = "arXiv",
    doi = "10.1103/PhysRevLett.80.5243",
    journal = "Phys. Rev. Lett.",
    volume = "80",
    pages = "5243--5246",
    year = "1998"
}

@misc{Pazarci:2026uqh,
    author = "Pazarci, Ali and Ghazanfari, Nadir and Gahramanov, Ilmar",
    title = "{Generalized Hamiltonian formalism for spatially nonlocal nonlinear differential equations}",
    eprint = "2609.22066",
    archivePrefix = "arXiv",
    primaryClass = "math-ph",
    month = "9",
    year = "2026"
}

@article{Ablowitz:2021kzd,
    author = "Ablowitz, Mark J. and Musslimani, Ziad H.",
    title = "{Integrable space-time shifted nonlocal nonlinear equations}",
    doi = "10.1016/j.physleta.2021.127516",
    journal = "Phys. Lett. A",
    volume = "409",
    pages = "127516",
    year = "2021"
}

@article{Basu-Mallick:2023uex,
    author = "Basu-Mallick, B. and Sinha, Debdeep",
    title = "{Integrable coupled bosonic massive Thirring model and its nonlocal reductions}",
    eprint = "2307.00351",
    archivePrefix = "arXiv",
    primaryClass = "nlin.SI",
    doi = "10.1007/JHEP03(2024)071",
    journal = "JHEP",
    volume = "2024",
    number = "03",
    pages = "071",
    year = "2024"
}

@article{Li:2024bpu,
    author = "Li, Jian and Duan, Junshen and Li, Yan and Li, Chuanzhong",
    title = "{Multiple mixed solutions of the nonlocal sine-Gordon equation}",
    doi = "10.1140/epjc/s10052-024-12659-z",
    journal = "Eur. Phys. J. C",
    volume = "84",
    number = "4",
    pages = "398",
    year = "2024",
    note = "[Erratum: Eur.Phys.J.C 84, 510 (2024)]"
}

@misc{Costello:2019tri,
    author = "Costello, Kevin and Yamazaki, Masahito",
    title = "{Gauge Theory And Integrability, III}",
    eprint = "1908.02289",
    archivePrefix = "arXiv",
    primaryClass = "hep-th",
    reportNumber = "IPMU19-0110",
    month = "8",
    year = "2019"
}

@misc{Bittleston:2026tom,
    author = "Bittleston, Roland",
    title = "{Non-Linear Schr\"odinger and Korteweg-de Vries from 4d Chern-Simons Theory}",
    eprint = "2611.39230",
    archivePrefix = "arXiv",
    primaryClass = "hep-th",
    month = "11",
    year = "2026"
}

@article{Kruczenski:2003gt,
    author = "Kruczenski, Martin",
    title = "{Spin chains and string theory}",
    eprint = "hep-th/0311203",
    archivePrefix = "arXiv",
    reportNumber = "BRX-TH-539",
    doi = "10.1103/PhysRevLett.93.161602",
    journal = "Phys. Rev. Lett.",
    volume = "93",
    pages = "161602",
    year = "2004"
}

@article{Kruczenski:2004kw,
    author = "Kruczenski, M. and Ryzhov, A. V. and Tseytlin, Arkady A.",
    title = "{Large spin limit of $AdS_5\times S^5$ string theory and low-energy expansion of ferromagnetic spin chains}",
    eprint = "hep-th/0403120",
    archivePrefix = "arXiv",
    reportNumber = "BRX-TH-537",
    doi = "10.1016/j.nuclphysb.2004.05.028",
    journal = "Nucl. Phys. B",
    volume = "692",
    pages = "3--49",
    year = "2004"
}

@article{Takhtajan:1977rv,
    author = "Takhtajan, L. A.",
    title = "{Integration of the Continuous Heisenberg Spin Chain Through the Inverse Scattering Method}",
    doi = "10.1016/0375-9601(77)90727-7",
    journal = "Phys. Lett. A",
    volume = "64",
    pages = "235--237",
    year = "1977"
}

@article{Zakharov:1979jc,
    author = "Zakharov, V. E. and Takhtajan, L. A.",
    title = "{Equivalence of the nonlinear Schr\"odinger equation and the equation of a Heisenberg ferromagnet}",
    doi = "10.1007/BF01030253",
    journal = "Theor. Math. Phys.",
    volume = "38",
    pages = "17--23",
    year = "1979"
}

@article{Pohlmeyer:1975nb,
    author = "Pohlmeyer, K.",
    title = "{Integrable Hamiltonian Systems and Interactions Through Quadratic Constraints}",
    reportNumber = "DESY-75-28",
    doi = "10.1007/BF01609119",
    journal = "Commun. Math. Phys.",
    volume = "46",
    pages = "207--221",
    year = "1976"
}

@article{Lund:1976ze,
    author = "Lund, Fernando and Regge, Tullio",
    title = "{Unified Approach to Strings and Vortices with Soliton Solutions}",
    reportNumber = "PRINT-76-0513 (IAS,PRINCETON)",
    doi = "10.1103/PhysRevD.14.1524",
    journal = "Phys. Rev. D",
    volume = "14",
    pages = "1524",
    year = "1976"
}

@article{Zakharov:1973pp,
    author = "Zakharov, V. E. and Mikhailov, A. V.",
    title = "{Relativistically Invariant Two-Dimensional Models in Field Theory Integrable by the Inverse Problem Technique}",
    journal = "Sov. Phys. JETP",
    volume = "47",
    pages = "1017--1027",
    year = "1978"
}

@article{Berenstein:2002jq,
    author = "Berenstein, David Eliecer and Maldacena, Juan Martin and Nastase, Horatiu Stefan",
    title = "{Strings in flat space and pp waves from $\mathcal{N}=4$ super Yang-Mills}",
    eprint = "hep-th/0202021",
    archivePrefix = "arXiv",
    doi = "10.1088/1126-6708/2002/04/013",
    journal = "JHEP",
    volume = "2002",
    number = "04",
    pages = "013",
    year = "2002"
}

@article{Hollowood:2009tw,
    author = "Hollowood, Timothy J. and Miramontes, J. Luis",
    title = "{Magnons, their Solitonic Avatars and the Pohlmeyer Reduction}",
    eprint = "0902.2405",
    archivePrefix = "arXiv",
    primaryClass = "hep-th",
    doi = "10.1088/1126-6708/2009/04/060",
    journal = "JHEP",
    volume = "2009",
    number = "04",
    pages = "060",
    year = "2009"
}

@article{Aratyn:2000wr,
    author = "Aratyn, H. and Ferreira, L. A. and Gomes, J. F. and Zimerman, A. H.",
    title = "{The Complex sine-Gordon equation as a symmetry flow of the AKNS hierarchy}",
    eprint = "nlin/0007002",
    archivePrefix = "arXiv",
    doi = "10.1088/0305-4470/33/35/101",
    journal = "J. Phys. A",
    volume = "33",
    pages = "L331--339",
    year = "2000"
}

@article{Hofman:2006xt,
    author = "Hofman, Diego M. and Maldacena, Juan Martin",
    title = "{Giant Magnons}",
    eprint = "hep-th/0604135",
    archivePrefix = "arXiv",
    doi = "10.1088/0305-4470/39/41/S17",
    journal = "J. Phys. A",
    volume = "39",
    pages = "13095--13118",
    year = "2006"
}

@article{Spradlin:2006wk,
    author = "Spradlin, Marcus and Volovich, Anastasia",
    title = "{Dressing the Giant Magnon}",
    eprint = "hep-th/0607009",
    archivePrefix = "arXiv",
    doi = "10.1088/1126-6708/2006/10/012",
    journal = "JHEP",
    volume = "2006",
    number = "10",
    pages = "012",
    year = "2006"
}

@article{Chen:2006gea,
    author = "Chen, Heng-Yu and Dorey, Nick and Okamura, Keisuke",
    title = "{Dyonic giant magnons}",
    eprint = "hep-th/0605155",
    archivePrefix = "arXiv",
    reportNumber = "DAMTP-06-38",
    doi = "10.1088/1126-6708/2006/09/024",
    journal = "JHEP",
    volume = "2006",
    number = "09",
    pages = "024",
    year = "2006"
}

@article{Evans:1999mj,
    author = "Evans, J. M. and Hassan, M. and MacKay, N. J. and Mountain, A. J.",
    title = "{Local conserved charges in principal chiral models}",
    eprint = "hep-th/9902008",
    archivePrefix = "arXiv",
    reportNumber = "DAMTP-98-171, IMPERIAL-TP-98-99-21",
    doi = "10.1016/S0550-3213(99)00489-7",
    journal = "Nucl. Phys. B",
    volume = "561",
    pages = "385--412",
    year = "1999"
}

@article{Ma:2017cqk,
    author = "Ma, Li-Yuan and Shen, Shou-Feng and Zhu, Zuo-Nong",
    title = "{Soliton solution and gauge equivalence for an integrable nonlocal complex modified Korteweg-de Vries equation}",
    doi = "10.1063/1.5005611",
    journal = "J. Math. Phys.",
    volume = "58",
    number = "10",
    pages = "103501",
    year = "2017"
}

@article{Gurses:2020kve,
    author = {G{\"u}rses, Metin and Pekcan, Asl{\i}},
    title = "{Nonlocal KdV equations}",
    eprint = "2004.07144",
    archivePrefix = "arXiv",
    primaryClass = "nlin.SI",
    doi = "10.1016/j.physleta.2020.126894",
    journal = "Phys. Lett. A",
    volume = "384",
    pages = "126894",
    year = "2020"
}

@article{Arutyunov:2007tc,
    author = "Arutyunov, Gleb and Frolov, Sergey",
    title = "{On String S-matrix, Bound States and TBA}",
    eprint = "0710.1568",
    archivePrefix = "arXiv",
    primaryClass = "hep-th",
    reportNumber = "ITP-UU-07-50, SPIN-07-37, TCDMATH-07-15",
    doi = "10.1088/1126-6708/2007/12/024",
    journal = "JHEP",
    volume = "2007",
    number = "12",
    pages = "024",
    year = "2007"
}

@article{Jia:2022rvx,
    author = "Jia, Man and Lou, S. Y.",
    title = "{Integrable nonlinear Klein-Gordon systems with PT nonlocality and/or space-time exchange nonlocality}",
    eprint = "2202.08990",
    archivePrefix = "arXiv",
    primaryClass = "nlin.SI",
    doi = "10.1016/j.aml.2022.108018",
    journal = "Appl. Math. Lett.",
    volume = "130",
    pages = "108018",
    year = "2022"
}

@article{Cagnazzo:2012se,
    author = "Cagnazzo, A. and Zarembo, K.",
    title = "{B-field in $AdS_3/CFT_2$ Correspondence and Integrability}",
    eprint = "1209.4049",
    archivePrefix = "arXiv",
    primaryClass = "hep-th",
    reportNumber = "NORDITA-2012-67, UUITP-24-12",
    doi = "10.1007/JHEP11(2012)133",
    journal = "JHEP",
    volume = "2012",
    number = "11",
    pages = "133",
    year = "2012",
    note = "[Erratum: JHEP 04, 003 (2013)]"
}

@article{Hoare:2013lja,
    author = "Hoare, B. and Stepanchuk, A. and Tseytlin, A. A.",
    title = "{Giant magnon solution and dispersion relation in string theory in $AdS_3$x$S^3$x$T^4$ with mixed flux}",
    eprint = "1311.1794",
    archivePrefix = "arXiv",
    primaryClass = "hep-th",
    reportNumber = "IMPERIAL-TP-AS-2013-01, HU-EP-13-56",
    doi = "10.1016/j.nuclphysb.2013.12.011",
    journal = "Nucl. Phys. B",
    volume = "879",
    pages = "318--347",
    year = "2014"
}

@article{Zakharov:1972,
    author = "Zakharov, V. E. and Shabat, A. B.",
    title = "{Exact theory of two-dimensional self-focusing and one-dimensional self-modulation of waves in nonlinear media}",
    journal = "Sov. Phys. JETP",
    volume = "34",
    pages = "62--69",
    year = "1972"
}

@article{Ablowitz:2013,
    author = "Ablowitz, Mark J. and Musslimani, Ziad H.",
    title = "{Integrable nonlocal nonlinear Schr\"odinger equation}",
    doi = "10.1103/PhysRevLett.110.064105",
    journal = "Phys. Rev. Lett.",
    volume = "110",
    pages = "064105",
    year = "2013"
}

@article{Ablowitz:2016,
    author = "Ablowitz, Mark J. and Musslimani, Ziad H.",
    title = "{Inverse scattering transform for the integrable nonlocal nonlinear Schr\"odinger equation}",
    doi = "10.1088/0951-7715/29/3/915",
    journal = "Nonlinearity",
    volume = "29",
    pages = "915--946",
    year = "2016"
}

@article{Ablowitz:2016nzbc,
    author = "Ablowitz, Mark J. and Luo, Xu-Dan and Musslimani, Ziad H.",
    title = "{Inverse scattering transform for the nonlocal nonlinear Schr\"odinger equation with nonzero boundary conditions}",
    eprint = "1612.02726",
    archivePrefix = "arXiv",
    journal = "J. Math. Phys.",
    volume = "59",
    pages = "011501",
    doi="https://doi.org/10.1063/1.5018294",
    year = "2018"
}

@article{Yang:2017,
    author = "Yang, Jianke",
    title = "{General $N$-solitons and their dynamics in several nonlocal nonlinear Schr\"odinger equations}",
    eprint = "1712.01181",
    archivePrefix = "arXiv",
    primaryClass = "nlin.SI",
    doi = "10.1016/j.physleta.2018.10.051",
    journal = "Phys. Lett. A",
    volume = "383",
    pages = "328--337",
    year = "2019"
}

@article{Ablowitz:2017,
    author = "Ablowitz, Mark J. and Musslimani, Ziad H.",
    title = "{Integrable nonlocal nonlinear equations}",
    eprint = "1610.02594",
    archivePrefix = "arXiv",
    doi = "10.1111/sapm.12153",
    journal = "Stud. Appl. Math.",
    volume = "139",
    pages = "7--59",
    year = "2017"
}

@article{Chen:2018,
    author = "Chen, Kui and Deng, Xiao and Lou, Senyue and Zhang, Da-jun",
    title = "{Solutions of local and nonlocal equations reduced from the AKNS hierarchy}",
    eprint = "1710.10479",
    archivePrefix = "arXiv",
    doi = "10.1111/sapm.12215",
    journal = "Stud. Appl. Math.",
    volume = "141",
    pages = "113--141",
    year = "2018"
}

@article{Ablowitz:2017sg,
    author = "Ablowitz, Mark J. and Feng, Bao-Feng and Luo, Xu-Dan and Musslimani, Ziad H.",
    title = "{Inverse scattering transform for the nonlocal reverse space-time sine-Gordon, sinh-Gordon and nonlinear Schr\"odinger equations with nonzero boundary conditions}",
    eprint = "1703.02226",
    archivePrefix = "arXiv",
    doi = "10.1111/sapm.12222",
    journal = "Stud. Appl. Math.",
    volume = "141",
    pages = "267--307",
    year = "2018"
}

@article{Gurses:2018neg,
    author = "G{\"u}rses, Metin and Pekcan, Asl{\i}",
    title = "{(2+1)-dimensional local and nonlocal reductions of the negative AKNS system: soliton solutions}",
    eprint = "1808.00834",
    archivePrefix = "arXiv",
    primaryClass = "nlin.SI",
    doi = "10.1016/j.cnsns.2018.11.016",
    journal = "Commun. Nonlinear Sci. Numer. Simul.",
    volume = "71",
    pages = "161--173",
    year = "2019"
}

@article{Yang:2018,
    author = "Yang, Bo and Yang, Jianke",
    title = "{Transformations between nonlocal and local integrable equations}",
    eprint = "1705.00332",
    archivePrefix = "arXiv",
    doi = "10.1111/sapm.12195",
    journal = "Stud. Appl. Math.",
    volume = "140",
    pages = "178--201",
    year = "2018"
}

@article{Ma:2015,
    author = "Ma, Li-Yuan and Zhu, Zuo-Nong",
    title = "{Nonlocal nonlinear Schr\"odinger equation and its discrete version: soliton solutions and gauge equivalence}",
    eprint = "1503.06909",
    archivePrefix = "arXiv",
    doi = "10.1063/1.4960818",
    journal = "J. Math. Phys.",
    volume = "57",
    pages = "083507",
    year = "2016"
}

@article{Gadzhimuradov:2016,
    author = "Gadzhimuradov, T. A. and Agalarov, A. M.",
    title = "{Towards a gauge-equivalent magnetic structure of the nonlocal nonlinear Schr\"odinger equation}",
    doi = "10.1103/PhysRevA.93.062124",
    journal = "Phys. Rev. A",
    volume = "93",
    pages = "062124",
    year = "2016"
}

@misc{Gahramanov:2026ext,
    author = "Gahramanov, Ilmar and Pazarci, Ali",
    title = "{Nonlocal integrable equations from complexified string sigma models}",
    note = "in preparation",
    year = "2026"
}

@article{Hirota:1973,
    author = "Hirota, Ryogo",
    title = "{Exact envelope-soliton solutions of a nonlinear wave equation}",
    doi = "10.1063/1.1666399",
    journal = "J. Math. Phys.",
    volume = "14",
    pages = "805--809",
    year = "1973"
}

@article{Wadati:1973,
    author = "Wadati, Miki",
    title = "{The modified Korteweg-de Vries equation}",
    doi = "10.1143/JPSJ.34.1289",
    journal = "J. Phys. Soc. Jpn.",
    volume = "34",
    pages = "1289--1296",
    year = "1973"
}

@article{Ji:2017,
    author = "Ji, Jia-Liang and Zhu, Zuo-Nong",
    title = "{On a nonlocal modified Korteweg-de Vries equation: integrability, Darboux transformation and soliton solutions}",
    journal = "Commun. Nonlinear Sci. Numer. Simul.",
    volume = "42",
    pages = "699",
    doi= "https://doi.org/10.1016/j.cnsns.2016.06.015",
    year = "2017"
}

@article{Miura:1968,
    author = "Miura, Robert M.",
    title = "{Korteweg-de Vries equation and generalizations. I. A remarkable explicit nonlinear transformation}",
    doi = "10.1063/1.1664700",
    journal = "J. Math. Phys.",
    volume = "9",
    pages = "1202",
    year = "1968"
}

@misc{Gahramanov:2026kdv,
    author = "Gahramanov, Ilmar and Pazarci, Ali",
    title = "{Local and nonlocal Korteweg-de Vries equations from complexified string sigma models}",
    note = "in preparation",
    year = "2026"
}

@article{Date:1979,
    author = "Date, Etsuro",
    title = "{On a construction of multi-soliton solutions of the Pohlmeyer-Lund-Regge system and the classical massive Thirring model}",
    doi = "10.3792/pjaa.55.278",
    journal = "Proc. Japan Acad. A",
    volume = "55",
    pages = "278--281",
    year = "1979"
}

@article{Barashenkov:1987,
    author = "Barashenkov, I. V. and Getmanov, B. S.",
    title = "{Multisoliton solutions in the scheme for unified description of integrable relativistic massive fields. Non-degenerate $sl(2,\mathbb C)$ case}",
    doi = "10.1007/BF01218485",
    journal = "Commun. Math. Phys.",
    volume = "112",
    pages = "423--446",
    year = "1987"
}

@article{Xu:2022cauchy,
    author = "Xu, Hai-Jing and Zhao, Song-lin",
    title = "{Cauchy matrix solutions to some local and nonlocal complex equations}",
    eprint = "2205.08214",
    archivePrefix = "arXiv",
    primaryClass = "nlin.SI",
    doi = "10.1134/S0040577922110034",
    journal = "Theor. Math. Phys.",
    volume = "213",
    pages = "1513--1542",
    year = "2022"
}

@misc{Gahramanov:2026s5,
    author = "Gahramanov, Ilmar and Pazarci, Ali",
    title = "{Nonlocal vector NLS equations from strings on $\mathbb R_t\times S^5$}",
    note = "in preparation",
    year = "2026"
}

\end{document}